\documentclass[journal=apchd5,manuscript=article]{achemso}

\usepackage[version=3]{mhchem} 
\usepackage{xcolor}
\usepackage{float}

\author{Lucien Belzane}

\author{Antonio Balena}%
\author{Marianna D'Amato}%
\altaffiliation{Present address: Department of Physics, Humboldt-Universität zu
Berlin, 12489 Berlin, Germany}

\author{Alberto Bramati}

\author{Hanna Le Jeannic}%
\email{hanna.le-jeannic@cnrs.fr}

\affiliation{Laboratoire Kastler Brossel, Sorbonne Université, CNRS, ENS-PSL
Research University, Collège de France, Paris, France}%

\title{Nanostructures on optical nanofibers for enhanced and directional
emitter-waveguide coupling}


\begin{document}



\begin{abstract}

Tapered optical nanofibers constitute a promising platform for fiber-integrated
quantum photonics, owing to their strong evanescent fields and direct
compatibility with guided optical modes.
However, the coupling of a nearby emitter to a bare nanofiber remains
fundamentally limited.
Here, using three-dimensional finite-difference time-domain simulations, we
investigate how localized nanostructures directly patterned on tapered optical
nanofibers can be used to engineer emitter-waveguide coupling.
We consider two complementary classes of structures compatible with blurred
electron beam induced deposition on cylindrical substrates: plasmonic
nanoantennas inspired by half Yagi-Uda designs, and dielectric nanostructures.
We show that the plasmonic structures combine spontaneous-emission enhancement
and directional launching into the nanofiber.
For an emitter 10~nm from the antenna, the Purcell factor reaches $\sim 9$, the
directionality 0.9 with a forward collection efficiency up to $\sim 42\%$ of the
radiated power ($\sim 44\%$ in both directions).
In contrast, the dielectric structures provide a low-loss route for maximizing
the fraction of emission coupled to the guided mode, yielding coupling
efficiencies up to $\sim 70\%$, compared to $\sim 30\%$ for a bare nanofiber.
These results establish nanostructured optical nanofibers as a versatile
platform for tailoring light-matter interactions at the nanoscale and highlight
complementary strategies for realizing efficient and directional
fiber-integrated quantum interfaces.
\end{abstract}


\section{Introduction}
The efficient interaction between light and quantum emitters is a central
requirement for a wide range of applications, including nanoscale sensing
\cite{Degen_2017}, quantum information processing \cite{O_Brien2009}, and the
realization of quantum networks \cite{Kimble2008}.
Achieving high and controllable coupling between an emitter and a well-defined
optical mode remains a key challenge, as it requires both a high local density
of optical states and an efficient channel for photon collection and routing
\cite{Lodahl_RMP_2015}. 

Optical nanofibers provide a particularly attractive platform in this context.
Their subwavelength diameter leads to a significant evanescent field surrounding
the fiber, enabling strong interaction with nearby emitters \cite{Li_2024}.
This property has been extensively exploited in experiments involving cold atoms
\cite{Vetsch_2010}, molecules \cite{PhysRevA.97.043839}, nanoparticles
\cite{PraveenKamath:23}, and solid-state emitters coupled to guided modes of the
fiber \cite{doi:10.1021/acsphotonics.0c00820, Fujiwara:15}.
In particular, nanofibers offer a direct fiber-integrated interface, which is
highly desirable for scalable quantum photonic architectures.

However, despite these advantages, the coupling efficiency between an emitter
and the guided mode of a bare nanofiber remains fundamentally limited.
Indeed, for a dipole located near the fiber surface, a substantial fraction of
the emitted radiation is still lost into unguided modes due to the mismatch
between the dipole radiation pattern and the spatial profile of the guided mode
\cite{Almokhtar:14,Yalla_2012}.
For example, at most $\sim 28\%$ of the emission of an atom at the surface of a
nanofiber of optimal diameter is predicted to be channeled into the guided
modes,\cite{LeKien_2005} and $22\%$ has been measured for single quantum dots.\cite{Yalla_2012}
Various approaches have been proposed to overcome this limitation, including the
use of external gratings \cite{PhysRevLett.113.143601}, plasmonic nano-antennas
\cite{PhysRevResearch.4.043146,Xuan_2024}, tailored nanofibers
\cite{Nayak:11,Li_2018}, neighboring dielectric nanostructures
\cite{Resmi_2024}, or hybrid waveguides \cite{Patel2016}, which can enhance the
local density of states or redirect the emission into the guided mode.
Structured nanofibers and external nanostructures modify both the emission rate
of an emitter and its coupling to the guided mode,\cite{PhysRevLett.113.143601}
and they are used in this way for waveguide quantum electrodynamics.

\begin{figure}[H]
    \centering
    \includegraphics[width=0.7\linewidth]{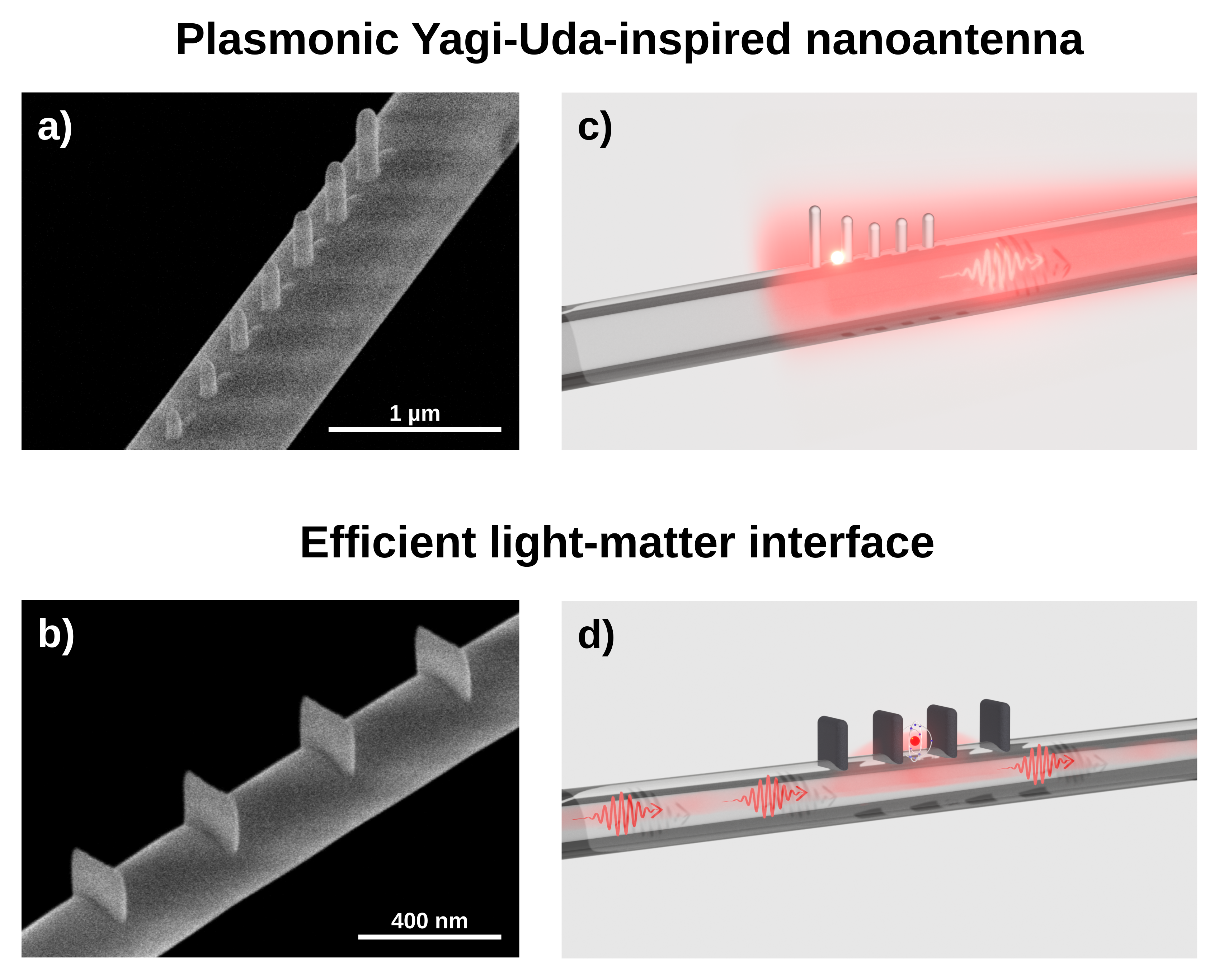}
\caption{(a,b) Scanning electron microscopy (SEM) images illustrating the fabrication capabilities of BEBID on
optical nanofibers: (a) pillars of different heights and (b) wall-like
structures.
(c) Schematic of a proposed plasmonic Yagi-Uda-inspired nanoantenna enabling
directional emitter-fiber coupling together with spontaneous-emission
enhancement.
(d) Schematic of a proposed dielectric nanostructure enhancing emitter-waveguide
coupling by increasing the fraction of emission collected into the guided mode.}
    \label{fig:intro}
\end{figure}

In this work, we explore possibilities offered by an alternative approach based
on the fabrication of localized nanostructures directly on the surface of a
tapered optical nanofiber.
Such structures can be fabricated using blurred electron beam induced deposition
(BEBID), a recent technique that enables deterministic and flexible patterning
on cylindrical substrates \cite{Balena_2025}.
In a previous study, this method was used to grow platinum nanoantennas on
nanofibers, allowing control of light scattering and directionality of a
travelling light field to free space, in the absence of a quantum emitter.
This technique offers flexibility in terms of both the geometry and material
composition of the deposited nanostructures\cite{damato2026}.
Figures~\ref{fig:intro}(a) and \ref{fig:intro}(b) illustrate this versatility,
showing pillars of different heights and wall-like structures fabricated
directly on optical nanofibers, respectively.

Here, we extend this approach to the regime of emitter-waveguide coupling.
Using three-dimensional Finite-Difference Time-Domain simulations (3D-FDTD), we
show that nanostructures directly patterned on tapered optical nanofibers can be
used to engineer both the efficiency and the directionality of emitter-fiber
coupling. 
Building on the fabrication capabilities offered by BEBID, we investigate two
complementary designs.
The possibility of controlling the individual pillar heights motivates the
investigation of metallic nanoantennas inspired by Yagi-Uda designs, which
provide directional launching into the nanofiber for a linearly polarized
emitter together with a Purcell enhancement of the emission rate
(Fig.~\ref{fig:intro}(c)).
Complementarily, the possibility of fabricating wall-like structures leads us to
consider dielectric nanostructures inspired by Bragg gratings and photonic
crystal-like patterns, which enhance the coupling of the emission into the
guided mode (Fig.~\ref{fig:intro}(d)).

In the following, we focus on the optimization of these two classes of
structures and discuss their respective advantages and limitations.
All simulations are performed for an emission wavelength at $\lambda=602$ nm,
compatible with the zero-phonon emission lines of the germanium-vacancy and
close to that of the tin-vacancy center ($\sim 619$~nm)\cite{Sachero_2026},
promising solid-state single-photon emitters with long spin coherence times. 
The dielectric design can be adapted to other emitters by rescaling its
geometrical parameters.
The plasmonic design can only be rescaled over a small range, because of the
dispersion of aluminum, but its resonance can still be tuned through the feed
length.

\section{Results and discussion}
\subsection{Directional plasmon-enhanced coupling with a half-Yagi-Uda nanoantenna}

\begin{figure}[H]
    \centering
    \includegraphics[width=0.8\linewidth]{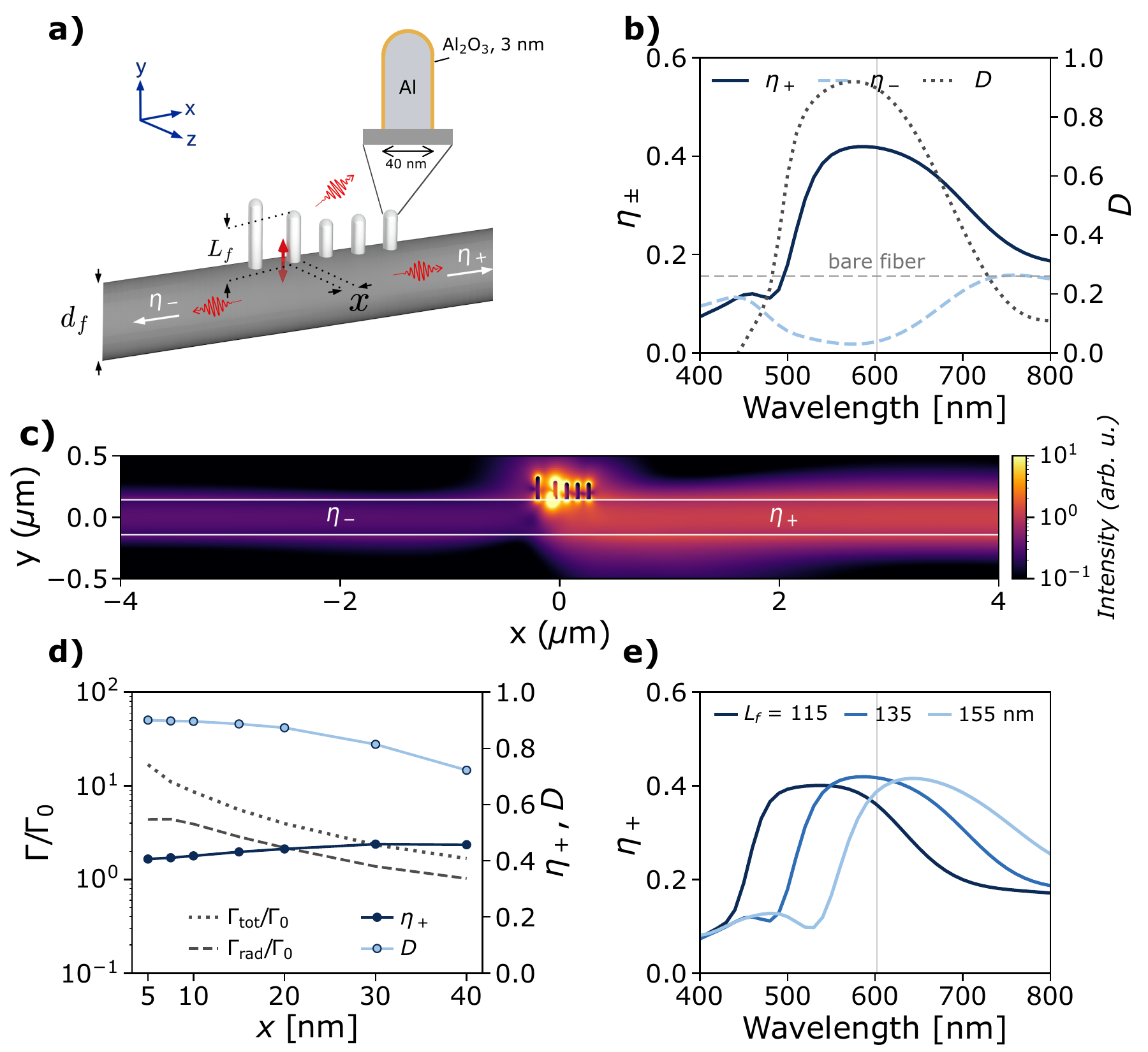}
    \caption{a) Schematic of the half Yagi-Uda plasmonic nanoantenna integrated
    on the optical nanofiber, consisting of five aluminum pillars grown normal
    to the fiber surface: one reflector, one feed, and three directors.
    The length of each pillar is its height above the fiber surface, and the
    feed length is denoted $L_f$.
    A point dipole emitter, oriented normal to the fiber surface, is placed 10~nm
    above the surface, between the reflector and the feed, at a distance $x$
    from the surface of the feed.
    The reflector and director lengths follow the feed length as
    $L_{\mathrm{ref}}\approx1.23\,L_f$ and $L_d\approx0.81\,L_f$.
    b) Directional guided collection efficiencies $\eta^{+}$ (forward) and 
    $\eta^{-}$ (backward), together with the directionality $D$, as a function 
    of the emission wavelength, for $L_f = 135$~nm and $x = 10$~nm.
    The dashed line gives $\eta^\pm$ for a bare nanofiber.
    c) Electric field intensity map in a longitudinal cross-section of the 
    system, showing the near-field hotspot at the feed element and the strongly
    asymmetric launching of light into the guided mode of the nanofiber. 
    d) Purcell factor $F_{\mathrm{P}} = \Gamma_{\mathrm{tot}}/\Gamma_0$,
    radiative decay rate $\Gamma_{\mathrm{rad}}/\Gamma_0$, forward collection
    efficiency $\eta^{+}$, and directionality $D$ at 602~nm as a function of
    the emitter-feed separation $x$. 
    e) Guided collection efficiency $\eta^{+}$ as a function of wavelength for 
    three feed lengths, $L_{f}=115$, $135$, and $155$~nm, showing the spectral 
    tuning of the directional-coupling resonance and the evolution of its 
    maximum value.}
    
\label{fig:plasmonic}
\end{figure}

We first investigate the plasmonic strategy using a localized metallic 
nanostructure.
The electromagnetic response of the system was simulated with 3D-FDTD
calculations, using Tidy3D\cite{Tidy3D} with a non-uniform mesh for the
plasmonic antenna and the open-source package MEEP\cite{Oskooi_2010} for the
dielectric nanostructures.
The nanofiber was modeled as a silica cylinder ($n=1.45$) of diameter
$d_f\approx 280$~nm surrounded by air.
This diameter maximizes the coupling of a dipole emitting at 602~nm to the
guided mode of a bare nanofiber, which occurs for $d_f \approx 0.47\,\lambda$
\cite{LeKien_2005}.
Perfectly matched layers were applied on all boundaries of the simulation
domain, and symmetry planes were used when possible to reduce the computational
cost.

The geometry, shown in Fig.~\ref{fig:plasmonic}(a), is based on a half Yagi-Uda antenna.
It consists of five metallic pillars grown normal to the nanofiber surface and
aligned along the fiber axis: one reflector, one feed element and three
directors.
In a Yagi-Uda antenna, only the feed is driven, here by the near field of the
emitter, while the reflector and the directors are passive elements that scatter
the field radiated by the feed.
The reflector is longer than the feed and responds with a phase delay, whereas
the shorter directors respond with a phase advance.
With suitable subwavelength spacings, the scattered fields add in phase
on the director side and cancel on the reflector side, as in free-space optical
Yagi-Uda antennas\cite{Taminiau:08,Curto_2010,Kosako_2010}.
The length, diameter and spacing of each element can all be varied, and a full
optimization of these parameters in 3D-FDTD would take too much computation
time.
We therefore start from the design of Taminiau
\textit{et al.},\cite{Taminiau:08} who obtained the element lengths of an
aluminum Yagi-Uda antenna by scaling a standard radio-frequency design to the
plasmonic resonance of the feed.
We also use the same metal as in that work, aluminum, so that its design rules
can be applied directly and this material could be used with electron-beam-induced
processes \cite{Ishibashi_1991}. Its dispersive response is described by the Drude-Lorentz model of Raki\'c
\textit{et al.}\cite{Rakic_1998}. Gold pillars were also simulated, but did not give 
conclusive results.
Each pillar is a cylinder of 40~nm diameter with a hemispherical tip, covered
by a 3~nm layer of Al$_2$O$_3$ that accounts for the native oxide of aluminum,
and its length is defined as its height above the fiber surface.
We then refined this design at $\lambda = 602$~nm by varying one parameter at a
time around it: the spacings, the reflector and director lengths, and the
number of directors.
The optimized antenna has a center-to-center spacing of 160~nm between the
reflector and the feed, a spacing of 100~nm between the feed and the first
director and between consecutive directors, and three directors.
The reflector length of the starting design was already optimal.
Shorter directors could slightly increase the directionality further, but lower the forward
collection efficiency, and we choose the director length that maximizes the
fraction of the emission coupled into the forward guided mode.
All pillar lengths are then set from the feed length $L_f$, with
$L_{\mathrm{ref}} \approx 1.23\,L_f$ and $L_d \approx 0.81\,L_f$, which gives
$L_{\mathrm{ref}} = 166$~nm and $L_d = 110$~nm for the feed length
$L_f = 135$~nm used in the following.
This leaves two free parameters, the feed length $L_f$ and the emitter position,
which we vary below.
A point dipole, oriented normal to the fiber surface, is placed 10~nm above the
nanofiber surface, between the reflector and the feed, at a distance $x$ from
the surface of the feed.
We take $x = 10$~nm unless stated otherwise, the order of magnitude of the
radius of a small nanodiamond hosting a color center.
The optical response is computed over the 400-800~nm spectral range.

In a metallic nanostructure, part of the energy emitted by the dipole is
dissipated by ohmic losses in the metal, so a large total decay rate does not
guarantee a large emission into the guided mode.
For this reason, we compute separately the total decay rate
$\Gamma_{\mathrm{tot}}$, the radiative decay rate $\Gamma_{\mathrm{rad}}$ and
the decay rate into the guided mode $\Gamma_{\mathrm{wg}}$.
$\Gamma_{\mathrm{rad}}$ was obtained from the outward Poynting flux through a
closed surface surrounding the emitter and the nanostructure, and
$\Gamma_{\mathrm{tot}}$ by adding the power absorbed in the pillars.
All rates are normalized to the emission rate $\Gamma_0$ of the same dipole in
vacuum, which gives the Purcell factor $F_{\mathrm{P}}=\Gamma_{\mathrm{tot}}/\Gamma_0$.
The directional decay rates $\Gamma_{\mathrm{wg}}^\pm$ were obtained by
projecting the fields on transverse planes on either side of the emitter onto
the HE$_{11}$ mode of the nanofiber.
In the following, we characterize the system using the \textit{collection
efficiency} $\eta=\Gamma_{\mathrm{wg}}/\Gamma_{\mathrm{rad}}$, which quantifies
the fraction of the radiated power that is captured by the guided mode, the
directional collection efficiencies $\eta^\pm =
\Gamma_{\mathrm{wg}}^\pm/\Gamma_{\mathrm{rad}}$, such that $\eta=\eta^+ +
\eta^-$, the coupling efficiencies $\beta^\pm =
\Gamma_{\mathrm{wg}}^\pm/\Gamma_{\mathrm{tot}} =
\eta^\pm\,\Gamma_{\mathrm{rad}}/\Gamma_{\mathrm{tot}}$, with
$\beta = \beta^+ + \beta^-$, which also account for the power absorbed in the
metal, and finally the directionality 
\begin{equation}
D=\frac{\Gamma_{\mathrm{wg}}^+ - \Gamma_{\mathrm{wg}}^-}
{\Gamma_{\mathrm{wg}}^+ + \Gamma_{\mathrm{wg}}^-}.
\end{equation}

The spectral response of the half Yagi-Uda antenna is shown in
Fig.~\ref{fig:plasmonic}(b), where $\eta^+$, $\eta^-$ and $D$ are plotted as a
function of wavelength.
For a bare nanofiber, a linearly polarized dipole couples equally into the two
propagation directions.
Directional emission into a bare nanofiber is possible for a dipole circularly
polarized in the plane containing the fiber axis and the surface normal,
because the spin-orbit coupling of light in the evanescent
field links the handedness of the dipole to the propagation
direction,\cite{Petersen_2014,Mitsch_2014} but it requires control over the
polarization of the emitter transition.
The antenna studied here gives strongly asymmetric coupling between the forward
and backward directions for a linearly polarized dipole.
The wavelength of maximal forward coupling is set mainly by the feed length $L_f$.
As shown in Fig.~\ref{fig:plasmonic}(e), increasing $L_f$ shifts the maximum of
$\eta^+$ toward longer wavelengths, while its height stays close to 40\%.
For $L_f = 135$~nm, this maximum lies close to 602~nm, the wavelength for which
the fiber diameter was chosen.
At 602~nm, the directionality reaches $D \approx 0.9$, with a forward
collection efficiency $\eta^+ \approx 42\%$ of the radiated power and only
2\% in the backward direction.
The total collection efficiency is $\eta \approx 44\%$, higher than the value of
30\% for a bare nanofiber with the same dipole orientation.
Compared with the bare nanofiber, the antenna increases the fraction of radiated
power coupled to the fiber moderately and sends most of this guided light into a
single direction.
The maximum of $\eta^+$ is also broad, with $\eta^+ > 30\%$ between 520 and
700~nm and $D > 0.8$ between 520 and 630~nm,
which covers the spread of emission wavelengths caused by inhomogeneous broadening among 
solid-state emitters of the same species.

The field map of Fig.~\ref{fig:plasmonic}(c) shows a hotspot at the feed element
and a guided field that propagates mainly in one direction along the nanofiber.
At the feed, the concentration of the field also changes the spontaneous
emission rate, and for $x = 10$~nm the Purcell factor reaches $F_{\mathrm{P}}
\approx 9$ at 602~nm, because the plasmonic resonance of the feed increases the
local density of optical states at the emitter position.
About 55\% of this emission is absorbed in the aluminum, so that the coupling
efficiency into the forward guided mode, $\beta^+ \approx 19\%$, is only
slightly higher than for a bare nanofiber (16\%).
Since the total decay rate is also nearly four times larger, the emission rate into
the forward guided mode is about 4.5 times that of a bare nanofiber.

The BEBID technique can grow the nanostructure deterministically around an
emitter whose position has been located beforehand.
In this case, the smallest possible value of $x$ is set by the size of the emitter.
We vary $x$ from 5 to 40~nm in Fig.~\ref{fig:plasmonic}(d).
The Purcell factor decreases from 17 to 1.7 as the dipole moves away from the
feed, as expected for a near-field interaction with the antenna.
The directionality stays close to 0.9 up to $x = 20$~nm and drops to 0.7 at
40~nm, because a larger part of the emission bypasses the antenna and couples
to the fiber as for a bare nanofiber, equally in both directions.
Over the same range, $\eta^+$ stays between 41 and 46\%, while the absorption
in the metal decreases faster than the Purcell factor, so that $\beta^+$
increases from 11 to 28\%.
The choice of the emitter position is a compromise. The emission rate into
the forward guided mode is largest when the emitter sits close to the feed,
whereas a larger fraction of the emission reaches this mode when it sits
farther away.

The absorption in the aluminum limits the use of these antennas as quantum
interfaces, which need to collect the photons efficiently. For sensing, the
loss is less of a problem. A weak emitter placed at the hotspot of the
antenna, such as a single molecule or a nanoparticle, gives a larger detected
signal, because the Purcell enhancement at the feed increases its emission
while the directional coupling sends this emission into a single output of
the fiber. 
Dielectric nanostructures, which we study in the next section, do
not suffer from this absorption and couple a larger fraction of the emission
to the guided mode.

\subsection{Dielectric-based nanostructure for high coupling efficiency of
single-photon emission}

\begin{figure}[H]
    \centering
    \includegraphics[width=0.9\linewidth]{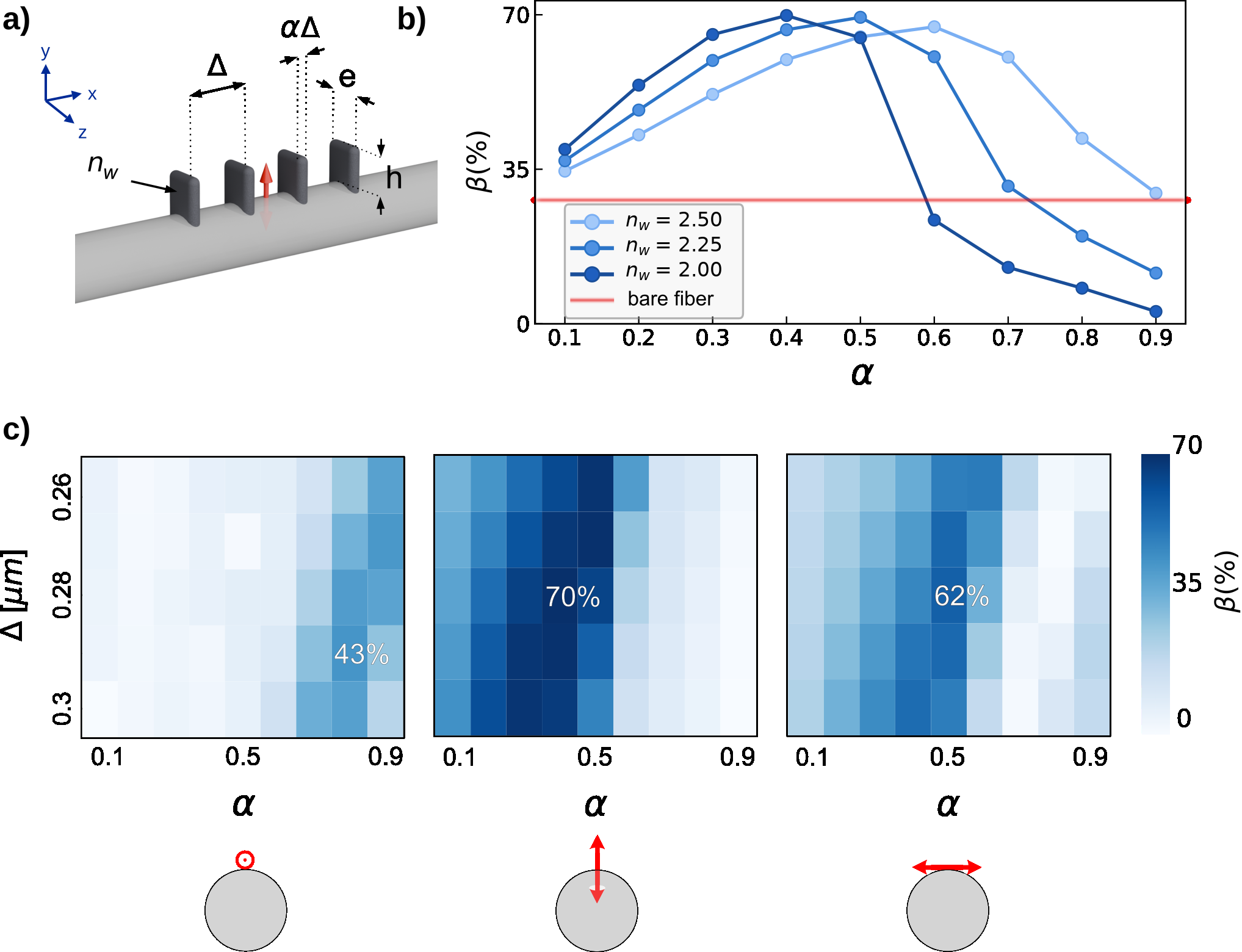}
    \caption{a) Schematic of the proposed dielectric ``four-wall'' nanostructure
    around a dipole (y-oriented) on a nanofiber, 
    where the different geometrical parameters ($\Delta$, $\alpha$, $e$, $h$)
    are indicated. 
    b) Coupling efficiency $\beta$ as a function of the duty cycle $\alpha$ at
    fixed $\Delta = $ 280~nm for wall refractive 
      indices $n_{\mathrm{w}} = 2.00$, $2.25$ and $2.50$, close to those of
      silicon nitride 
      ($n \approx 2.0$) and silicon carbide ($n \approx 2.6$).
      c) Example of optimization of the coupling 
      efficiency $\beta$ for different dipole orientations with $n_{\mathrm{w}} = 2.5$.}
    \label{fig:dielectric}
\end{figure}

As a complementary approach to plasmonic structures, we investigate in this
section the impact of localized dielectric nanostructures on the coupling
efficiency of a point dipole emitter to the guided mode of a tapered optical
nanofiber.

The design follows the principle of photonic-crystal structures, in which
periodically arranged elements suppress unwanted optical channels and favor
emission into a selected guided mode.
A conventional photonic-crystal structure would require tens of elements on the
nanofiber, which is slow to fabricate, sensitive to fabrication errors and
weakens the fiber, so we use a small number of scatterers on the fiber surface.
The structure presented below results from the optimization of three design
parameters: the number of elements, their lateral extent, and their longitudinal
arrangement.

Figure~\ref{fig:dielectric}(a) shows the resulting ``four-wall'' geometry, where
the emitter is located 10~nm above the nanofiber surface and surrounded by four
subwavelength dielectric elements.
Although the structure contains only four elements, it is conveniently
parameterized using a period $\Delta$ and a duty cycle $\alpha$, such that the
wall thickness along the fiber axis is given by $\alpha \Delta$ as for
photonic-crystal structures.
Each wall also has a lateral extent $e$ along $z$ and a height $h$ along $y$
(Fig.~\ref{fig:dielectric}(a)).

The simulations were performed with MEEP\cite{Oskooi_2010} for the same
nanofiber ($d_f = 280$~nm) and dipole position as in the previous section.
The structures are modeled as ideal dielectrics, with a real refractive index
and no absorption.

We characterize the coupling with the coupling efficiency
$\beta = \Gamma_{\mathrm{wg}}/\Gamma_{\mathrm{tot}}$ introduced for the
plasmonic antenna, where
$\Gamma_{\mathrm{wg}}$ is now summed over all guided modes supported by the
fiber.
For the ideal dielectric walls considered here, all the emitted power is
radiated, so that $\beta = \eta$.
In the single-mode regime considered in most of this section ($d_f = 280$~nm),
$\Gamma_{\mathrm{wg}}$ reduces to the emission into the fundamental HE$_{11}$
mode.
The total decay rate was extracted from the power emitted by the dipole, and the
guided decay rate from a modal decomposition of the fields on planes
perpendicular to the nanofiber axis.

The number of elements results from a compromise.
Extending the array, as in a true photonic crystal, does not improve the
coupling: evaluating the guided power through transverse fiber cross-sections at
increasing distances from the emitter, we found that it increases up to the
second element on each side of the dipole, and decreases beyond this point, as
each additional wall scatters part of the already-guided light out of the fiber.
We therefore retained two elements on each side of the emitter, the minimal
number of elements that preserves the maximum guided power while avoiding excess
out-scattering.
Consistently, structures with fewer or more elements lead to reduced coupling
efficiencies.

The lateral extent of the elements is the second design parameter.
Initial designs based on cylindrical pillars yielded a maximum coupling
efficiency of about 60\%.
We then progressively elongated the elements perpendicularly to the fiber axis
into wall-like structures, 
up to approximately 75\% of the nanofiber diameter ($e \approx 210$~nm), which
remains compatible with fabrication constraints.
The wall height is $h = $ 100~nm. 
This increases the coupling efficiency by up to ten percentage points, as wider
structures intercept a larger fraction of the emitted radiation and redirect it
into the guided mode.

Once the number and the width of the walls are fixed, we optimize their
longitudinal arrangement.
We compute $\beta$ for a $y$-oriented dipole as a function of the duty cycle
$\alpha$ at fixed period 
$\Delta = $ 280~nm, for several refractive indices of the wall material. 
We consider indices $n_{\mathrm{w}} = 2.00$, $2.25$ and $2.50$, close to those
of silicon nitride 
($n \approx 2.0$) and silicon carbide ($n \approx 2.6$), two dielectrics that
can be grown by electron-beam-induced deposition.\cite{Utke_2008,Shih_2022}
Figure~\ref{fig:dielectric}(b) shows that $\beta$ reaches 65--70\%, more than
twice the value for a bare nanofiber of optimized diameter.
The Purcell factor stays between 1.5 and 2, much smaller than with the
plasmonic antenna, so that the increase of $\beta$ comes from a larger share of
the emission going into the guided mode rather than from a larger total decay
rate.

Figure~\ref{fig:dielectric}(c) shows $\beta$ as a function of $\alpha$ and
$\Delta$ for walls of index $n_{\mathrm{w}} = 2.5$ and for the three orthogonal
dipole orientations, radial ($y$), tangential ($z$) and axial ($x$), 
with maximum values of about 70\%, 62\% and 43\%, respectively.
For the radial dipole, the maximum is obtained for $\Delta \approx 280$~nm and
$\alpha \approx 0.4$-$0.5$.
The $y$- and $z$-oriented dipoles have nearly the same optimal region in
parameter space, whereas the $x$-oriented dipole reaches its maximum where the
other two orientations are close to their minima.
The maxima are broad, and $\beta$ stays above 65\% for variations of $\Delta$ of
several tens of nanometers and of $\alpha$ of 0.1 around the optimum.

The optimal configuration for maximizing $\beta$ depends on the dipole orientation.
This behavior can be understood from the structure of the fundamental
$\mathrm{HE}_{11}$ mode of the nanofiber.
This hybrid mode supports two degenerate polarizations, $\mathrm{HE}_{11}^{y}$
and $\mathrm{HE}_{11}^{z}$, each exhibiting both a transverse ($y$ or $z$) and a
longitudinal ($x$) electric-field components.\cite{LeKien_2005}

Depending on its orientation, a dipole couples to different components of the
modal electric field.
For an emitter located on the $y$ axis ($z=0$, see Fig.
\ref{fig:dielectric}(c)), a $y$-oriented dipole couples to the transverse $y$
component of $\mathrm{HE}_{11}^{y}$, while a $z$-oriented dipole couples to the
transverse $z$ component of $\mathrm{HE}_{11}^{z}$.
These transverse components respond similarly to the nanostructures, explaining
why both dipole orientations favor nearly identical geometrical configurations.

In contrast, a similarly positioned $x$-oriented dipole couples primarily, albeit
weakly, to the longitudinal $x$ component of $\mathrm{HE}_{11}^{y}$.
Although the transverse and longitudinal components share the same axial
dependence in a propagating mode, they exhibit a relative phase shift of
$\pi/2$\cite{LeKien_2005}.
When forward- and backward-propagating fields interfere, as in the presence of
scattering nanostructures, this phase relationship can lead to different axial
intensity distributions for the transverse and longitudinal
components\cite{Sadgrove_note}.
Consequently, the nanostructures can affect their coupling differently,
providing a possible explanation for the distinct optimal geometry observed for
the axial dipole.

The remaining 30\% of the emission goes into free-space radiation modes.

\begin{figure}[H]
    \centering
    \includegraphics[width=\linewidth]{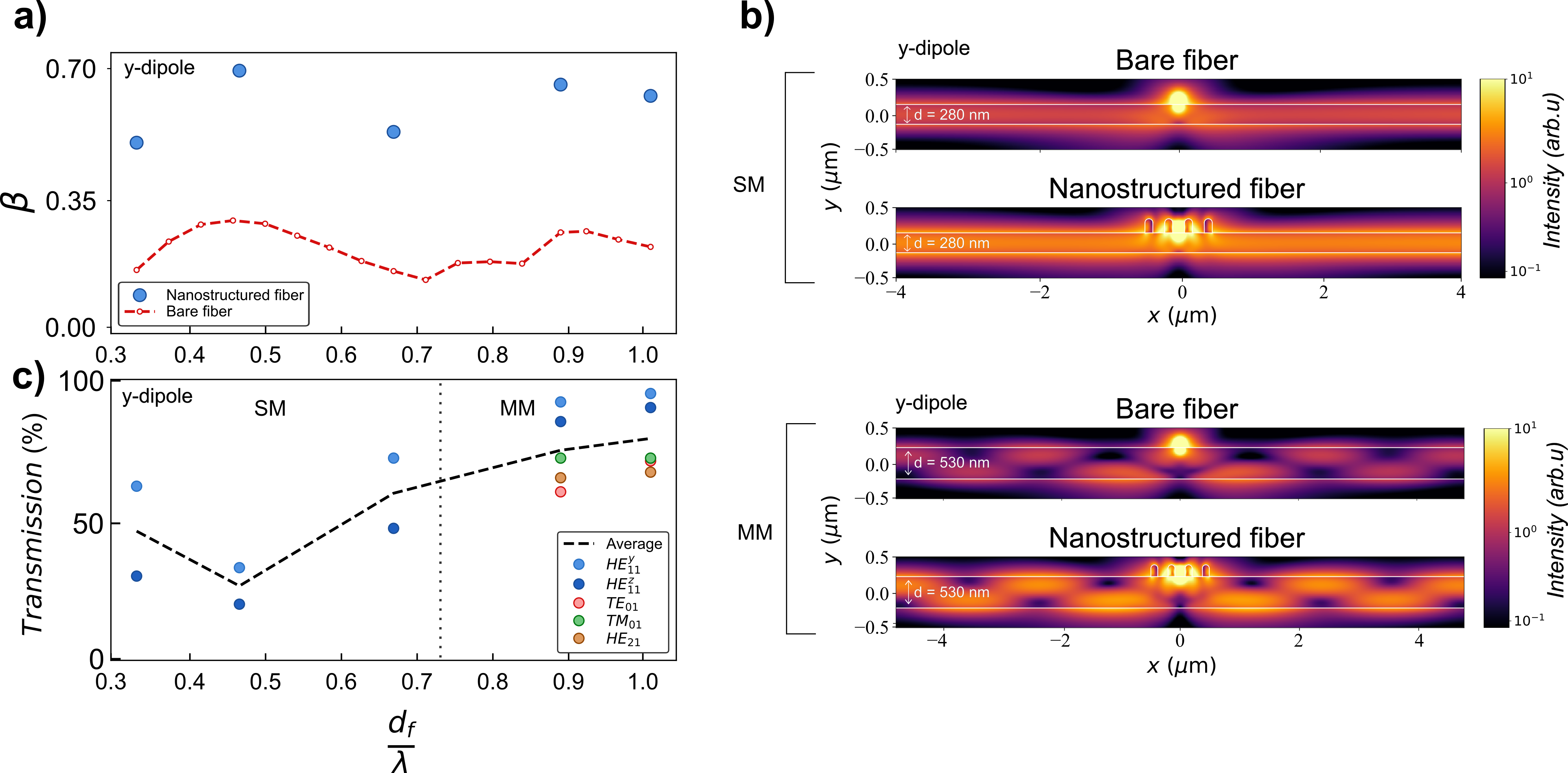}
    \caption{Evolution of the coupling efficiency and transmission of the
    "4-walls" based nanostructure as a function of the nanofiber diameter.
    a) Comparison of coupling efficiency $\beta$ between a bare tapered optical
    nanofiber (red line) and the optimized "4-walls" structure (blue dots), as a
    function of the fiber diameter–to–dipole wavelength ratio.
    b) Electric-field intensity maps in a longitudinal cross-section of the
    fiber, for a single-mode case ($d_f=280$~nm, left) and a multimode case
    ($d_f=530$~nm, right), each shown without (top) and with (bottom) the
    dielectric structure, illustrating the enhanced funneling of the dipole
    emission into the guided mode in the presence of the walls.  
    c) Transmission of the first optical guided modes of the nanofiber in the
    presence of the structure, as a function of the fiber diameter–to–dipole
    wavelength ratio.
    The single-mode and multimode regions are indicated.
    The averaged transmission is indicated in a black dashed line.}
    \label{fig:transmission}
\end{figure}

We next analyze the optimized coupling efficiency for different fiber
diameter-to-wavelength ratios and assess the impact of the dielectric structure
on guided-mode transmission.
As shown in Fig.~\ref{fig:transmission}(a), high coupling efficiencies can be
maintained over a broad range of diameters, including in the multimode regime.
For each diameter, an optimization of the geometrical parameters yields coupling
efficiencies exceeding 50\%, with a maximum of about 70\% for $d_f/\lambda =
0.47$.
Interestingly, the dependence of the optimized coupling efficiency on the
normalized fiber diameter follows the same qualitative trend as in the
bare-fiber case, but with a systematic upward shift.
In particular, the secondary maximum known to occur in the multimode regime for
bare nanofibers is preserved and significantly enhanced, increasing from
approximately 25\% to about 65\% in the presence of the dielectric structure.
In the multimode regime, $\beta$ includes the emission into the higher-order
modes TE$_{01}$, TM$_{01}$ and HE$_{21}$, which can be guided 
through adiabatic tapers with near-unity transmission.\cite{Ravets_2013} 
This summed efficiency is the relevant figure of merit for applications in
which all guided light is detected, such as sensing or photon counting.
For interfaces with standard single-mode fibers, or when photon
indistinguishability is required, only the fraction coupled to the
fundamental HE$_{11}$ mode is useful, and this fraction is lower than the
values of $\beta$ given here, as previously emphasized for quantum dots
coupled to multimode nanofibers.\cite{Gaio_2016}
To gain further physical insight into this behavior,
Fig.~\ref{fig:transmission}(b) compares the spatial distribution of the
electric-field intensity for two representative fiber diameters, corresponding
to a single-mode case ($d_f=280$~nm) and a multimode case ($d_f=530$~nm), both
with and without the dielectric structure.
In both regimes, the field inside the nanofiber is stronger with the walls than
without them, since a larger part of the dipole emission goes into the guided
modes.
The field maps agree with the small Purcell factor of 1.5-2: the walls increase
the coupling mainly by sending more of the emitted light into the nanofiber
rather than by changing the total decay rate.

We then evaluate the transmission of guided modes through the nanostructured
region as a function of $d_f/\lambda$, as shown in
Fig.~\ref{fig:transmission}(c).
In the single-mode regime, the transmission is relatively low (25-30\%), which
can be attributed to the strong interaction between the guided field and the
dielectric elements, as the mode is highly evanescent and therefore sensitive to
scattering and reflection at the patterned section.
As the fiber diameter increases, the guided modes become more confined within
the fiber, reducing their overlap with the nanostructure and leading to a
progressive increase in transmission.
In the multimode regime, the average transmission of the guided modes reaches
values on the order of 70-75\% near the diameter corresponding to the optimized
coupling efficiency.
We note that, in the multimode regime, the reported transmission values
correspond to mode-resolved transmission coefficients and do not account for
intermodal interference or phase-dependent beating effects.
They should therefore be interpreted as indicative of the intrinsic scattering
losses introduced by the structure rather than as a complete description of
multimode propagation.
Overall, these results show that the proposed dielectric structure enables a
substantial enhancement of emitter-waveguide coupling while remaining compatible
with moderate propagation losses, particularly for larger fiber diameters
(multimode) where both high coupling efficiency and reasonable transmission can
be achieved.

\section{Conclusion}

In this work, we have investigated how some nanostructures directly fabricated
on tapered optical nanofibers can be used to tailor and optimize emitter-fiber
coupling.
Using 3D-FDTD simulations, we considered two complementary classes of structures
compatible with BEBID: metallic nanoantennas inspired by half Yagi-Uda designs,
and dielectric nanostructures designed to enhance guided-mode collection.
We first showed that plasmonic half-Yagi-Uda nanoantennas combine
spontaneous-emission enhancement with directional launching into the nanofiber.
For an emitter 10~nm from the feed, these structures yield a Purcell factor of
$\sim 9$ and a directionality $D \approx 0.9$, so that the emission rate into
the forward guided mode is about 4.5 times that of a bare nanofiber.

These results highlight the ability of plasmonic nanostructures to control not
only the emission rate of a nearby emitter, but also the propagation direction
of the emitted light within the fiber. However, about half of the emitted power is absorbed in the metal, which limits the forward coupling efficiency to $\beta^{+} \approx 19\%$. 
This loss is a drawback for quantum-optics applications that require efficient
photon collection, and it matters less for sensing, where the gain in emission
rate and directionality dominates.

Then we showed that localized ideal dielectric walls are better suited to
increasing the fraction of the emission coupled to the guided mode.
A simple four-wall geometry, made of ideal dielectric walls with refractive
indices close to those of SiN and SiC, enables coupling efficiencies ($\beta$)
up to $\sim 70\%$, compared to $\sim 30\%$ for a bare nanofiber.
The walls increase the decay rate into the guided mode and reduce the decay rate
into radiation modes, with a Purcell factor of only 1.5 to 2.

This performance is comparable to that of nanofiber-based cavities, for which
simulations predict coupling efficiencies of $\sim 70\%$ for a tunable composite
photonic crystal cavity with 300 slats,\cite{Yalla_2020} $\sim 80\%$ for an
emitter inside an air groove of a cavity with 35 grating periods,\cite{Li_2018}
above $80\%$ for a dipole in nanofiber Bragg cavities,\cite{Sakamoto_2025}
and up to $94\%$ for an atom in a lossless fiber-Bragg-grating
cavities.\cite{LeKien_2009} It also slightly exceeds the channeling efficiency
of $65\%$ estimated from simulations, consistent with the measured enhancement,
for a single quantum dot on a composite photonic crystal
cavity.\cite{PhysRevLett.113.143601} Our efficiency of $\sim
70\%$ is, moreover, obtained in a simple waveguide regime.
The geometry of the four walls is optimized but the response does not rely on a
narrow resonance.
No tuning mechanism of the kind developed for nanofiber cavities is
needed,\cite{Yalla_2020} and the structure contains four localized elements
instead of the tens to hundreds of grating periods of cavity-based designs.

Coupling efficiencies above 50\% are also obtained over a broad range of fiber
diameters, when summed over all guided modes in the multimode regime, where the
transmission of the guided modes through the structure rises to 70-75\%.
This last feature is particularly relevant given that the mechanical fragility
of thin structured nanofibers has recently motivated cavity designs at larger
diameters:\cite{Sakamoto_2025} 
the present bottom-up approach, which removes no material from the fiber, can
also be used with these larger and more robust fibers.

Taken together, these results reveal two complementary routes for controlling
emitter-waveguide coupling on a fiber-integrated architecture: a plasmonic route
combining Purcell enhancement and directional emission, and a dielectric route
better suited to low-loss and efficient photon collection.
Platinum nanostructures have already been grown on suspended nanofibers with
BEBID,\cite{Balena_2025} and the same technique could be used with other
precursors to fabricate the aluminum antenna and the dielectric walls studied
here.
The compatibility of both approaches with direct nanostructure fabrication on
cylindrical substrates opens promising perspectives for experimentally
realizable fiber-based quantum photonic devices, including enhanced
single-photon sources, directional light-matter interfaces, and nanofiber
platforms for waveguide quantum electrodynamics.

\section{Author contributions}
L.B. performed all numerical simulations, analyzed the results, and prepared the figures.
L.B., A. Balena, and H.L.J. conceived and designed the project.
A. Balena fabricated the nanostructures shown in Fig.~\ref{fig:intro}, with
support from L.B. .
M.D. and A. Balena developed the fabrication recipe for the dielectric nanostructures.
H.L.J. and A. Bramati supervised the project.
L.B. and H.L.J. wrote the manuscript, with input from all authors.

\begin{acknowledgement}

The authors thank Althéa Housset for fruitful discussions as well as Mathieu
Mivelle for inputs on the plasmonic simulations. 
This work was supported by the Plan France 2030 through the project
ANR-22-PETQ-0013 and by the French Agence Nationale de la
Recherche through the ANR-JCJC2023 program.
A. Ba. acknowledges funding from the European Union’s Horizon 2020
research and innovation program under the Marie Sklodowska-Curie ``SPEEDBUMPS''
grant agreement (No. 101106602).
A. Br. is a member of IUF (Institut Universitaire de France).

\end{acknowledgement}




\bibliography{biblio}

\end{document}